%% file: Arxiv2027.tex
\documentclass[letterpaper]{article} % DO NOT CHANGE THIS
\usepackage[preprint]{aaai2027}
\usepackage[hyphens]{url}  % DO NOT CHANGE THIS
\usepackage{graphicx} % DO NOT CHANGE THIS
\usepackage{natbib}  % DO NOT CHANGE THIS AND DO NOT ADD ANY OPTIONS TO IT
\usepackage{caption} % DO NOT CHANGE THIS AND DO NOT ADD ANY OPTIONS TO IT
\usepackage{algorithm}
\usepackage{algorithmic}

\usepackage{newfloat}
\usepackage{listings}
\DeclareCaptionStyle{ruled}{labelfont=normalfont,labelsep=colon,strut=off} % DO NOT CHANGE THIS
\floatstyle{ruled}
\newfloat{listing}{tb}{lst}{}
\floatname{listing}{Listing}

\usepackage{booktabs}
\usepackage{amsmath}
\usepackage{amssymb}
\title{Learning Transferable Channels for Exact-Budget Domain Generalization in Cross-Subject EEG Emotion Recognition}
\author{
    Qiang Wang,
    Liying Yang\corresponding,
    Jiayun Song
}
\affiliations{
    School of Computer Science and Technology, Xidian University, Xi'an 710126, China\\
    qiang.wang@stu.xidian.edu.cn, yangliying1208@163.com, syj@stu.xidian.edu.cn
}

\begin{document}

\maketitle

\begin{abstract}
Cross-subject electroencephalography (EEG) emotion recognition aims to generalize models trained on source subjects to unseen target subjects without target-domain calibration. Existing domain generalization methods address inter-subject shifts through representation learning while retaining full-channel inputs, which may preserve redundant or subject-specific signals and increase acquisition costs. To address these limitations, we propose TACL-DG, a transferability-aware channel learning framework that learns a fixed subset of $K$ channels from source data to achieve exact-budget domain generalization. Specifically, TACL-DG constructs source-to-source meta-transfer tasks in which the predictor is adapted on one source subject and evaluated on the remaining subjects, thereby learning channel utility based on cross-subject transferability. To enforce an exact channel budget, a straight-through estimator enables end-to-end optimization of a discrete hard Top-$K$ mask, allowing channel transferability to be evaluated under the resulting $K$-channel input structure. Furthermore, we introduce a Pareto gradient aggregation strategy to coordinate the transfer optimization directions induced by diverse source subjects. Once trained, the learned channel subset is used to prune the input space and corresponding model parameters, yielding a sparse predictor without target subject adaptation. Experiments on three benchmark EEG datasets demonstrate that TACL-DG achieves competitive performance using only 12 fixed channels, substantially reducing EEG acquisition requirements while lowering FLOPs by approximately 56\% on 62-channel datasets.
\end{abstract}

% Uncomment the extended-version link once its arXiv URL is available.
\begin{links}
    \link{Code}{https://github.com/qwangwl/TACL-DG}
\end{links}

\section{Introduction}
EEG-based emotion recognition plays an important role in affective brain--computer interfaces, mental health monitoring, and natural human--computer interaction~\cite{alarcao2017emotions}. However, deploying an EEG recognition model to unseen users remains challenging because neural responses vary substantially across subjects due to differences in physiology, affective patterns, and acquisition conditions~\cite{apicella2024toward, wang2024research}. Domain generalization (DG) addresses this challenge by learning from multiple source subjects without accessing data from the target subject, thereby enabling calibration-free recognition~\cite{zhou2022domain, li2026cross}. Existing EEG DG studies, however, largely assume that the full set of electrodes available during training will also be acquired at deployment. This assumption limits practical applicability, as high-density EEG systems increase hardware cost, preparation time, and user burden~\cite{apicella2022survey}. Real-world cross-subject recognition therefore requires more than generalization alone: the model must preserve performance on unseen subjects while operating under a fixed and limited acquisition budget~\cite{kommineni2026multi}. This motivates exact-budget domain generalization, where full-channel source recordings are available for training, but deployment on every unseen subject is restricted to a single fixed $K$-channel subset learned exclusively from the source domains.

This deployment constraint reveals a gap in most existing EEG DG methods, which optimize cross-subject robustness within a predefined, typically full-channel, sensing interface. Approaches based on data augmentation~\cite{wang2024dmmr}, distribution alignment~\cite{zhao2021plug}, or domain-invariant feature learning~\cite{shen2022contrastive} may improve learned representations but leave channel acquisition outside the learning objective. This omission matters because inter-subject variability can already arise at the channel level, as electrodes differ in their sensitivity to affective states, physiological characteristics, artifacts, and acquisition noise~\cite{yang2024spectral}. Consequently, some channels may encode transferable affective information, whereas others may emphasize subject-specific patterns whose influence may not be fully mitigated through representation learning. A fixed deployment budget therefore motivates learning not only how EEG signals should be encoded, but also which channels should form the sensing interface for unseen subjects.

A straightforward approach to learning such a sensing interface is to combine an existing EEG domain generalization model with a conventional channel selector~\cite{msonda2021feature}. However, this decoupled strategy has two limitations. First, conventional selectors typically rank electrodes according to source-domain statistics or classification performance, thereby assessing their discriminability on observed source subjects rather than their transferability under subject shift~\cite{xu2021eeg, zheng2016multichannel}. A highly ranked channel may encode transferable affective information, but its apparent utility may also reflect subject-specific correlations within the source population. Second, conventional channel selection is typically separated from predictor learning. Selecting channels before training prevents the predictor from exploiting full-channel source supervision, whereas post-hoc selection does not explicitly optimize the predictor for sparse deployment. These limitations motivate a joint framework that retains full-channel source supervision for predictor learning while evaluating candidate $K$-channel subsets through cross-subject transfer.

To this end, we propose TACL-DG, a transferability-aware channel learning framework for exact-budget domain generalization. TACL-DG jointly learns a generalizable EEG predictor and its exact-budget input structure. TACL-DG constructs source-to-source support--query tasks in which a predictor is adapted on one source subject and evaluated on the remaining subjects under a shared channel mask. The resulting query losses jointly optimize the predictor and channel scores, so that channel utility is learned from cross-subject transfer rather than pooled-source discriminability. A global hard Top-$K$ mask is optimized using a Straight-Through Estimator (STE), ensuring that the sparse transfer branches use exactly $K$ channels during training and that the same cardinality is retained at deployment. Because different support subjects may induce conflicting transfer optimization directions, Pareto gradient aggregation~\cite{desideri2012multiple,sener2018multi} coordinates these directions when jointly updating the predictor parameters and shared channel scores. After training, only the selected input channels are retained, while model parameters associated with the unselected channels are pruned. The resulting standalone sparse predictor requires neither target adaptation nor acquisition of unselected electrodes. 

The main contributions of this paper are as follows:
\begin{enumerate}
\item We formulate cross-subject EEG emotion recognition under a strict acquisition budget as exact-budget domain generalization, in which both the predictor and a fixed $K$-channel subset are learned exclusively from source subjects.
\item This paper proposes TACL-DG, which jointly learns the predictor and a globally shared channel structure through source-to-source meta-transfer. An STE-optimized hard Top-$K$ mask enforces exact channel cardinality, while Pareto gradient aggregation coordinates conflicting transfer optimization directions across source subjects.
\item Experiments conducted on three public EEG datasets demonstrate that TACL-DG achieves competitive performance using only 12 fixed channels while reducing FLOPs by approximately 56\% on the 62-channel datasets.
\end{enumerate}

\section{Related Work}
\subsection{Cross-Subject EEG Emotion Recognition}

Cross-subject EEG emotion recognition aims to learn affective representations across individuals with different EEG distributions~\cite{he2019transfer}. Existing methods mainly follow domain adaptation or domain generalization. Domain adaptation reduces source--target discrepancies through representation alignment but requires unlabeled EEG from the target subject during training~\cite{li2018cross,zhao2021plug, zhou2023pr}. In contrast, domain generalization learns exclusively from source subjects and evaluates on unseen individuals. CLISA aligns responses from different subjects exposed to the same emotional stimuli through contrastive learning~\cite{shen2022contrastive}, whereas DMMR combines cross-subject mutual reconstruction with hidden-layer augmentation and noise perturbation~\cite{wang2024dmmr}. Despite their different mechanisms, these approaches optimize transferable representations within a predefined, typically full-channel sensing interface. They determine how acquired signals should be encoded, but not which electrodes should be acquired under a strict budget. TACL-DG extends cross-subject generalization from predictor learning to input-structure learning, using inter-subject transfer performance to optimize a shared channel subset.

\subsection{EEG Channel Selection for Exact-Budget Acquisition}

Reducing EEG acquisition costs requires identifying a compact channel subset while preserving task-relevant neural information. Classical filter-based methods rank electrodes using statistical criteria such as ReliefF or normalized mutual information~\cite{zhang2016relieff,wang2019channel}. More recent studies have explored graph- and attention-based channel selection~\cite{lin2023eeg}, metaheuristic subset optimization~\cite{kouka2023eeg}, and brain-network-guided electrode screening~\cite{qu2024hybrid,valderrama2025identifying}. Nevertheless, these methods generally determine channel utility from classification performance, feature statistics, or attention weights derived from observed data, while cross-subject robustness is evaluated after rather than directly optimized during selection. In contrast, TACL-DG explicitly incorporates cross-subject transferability into channel learning by embedding a globally shared hard Top-$K$ mask into source-to-source meta-transfer tasks.

\section{Method}

\begin{figure*}[t]
    \centering
    \includegraphics[width=0.98\linewidth]{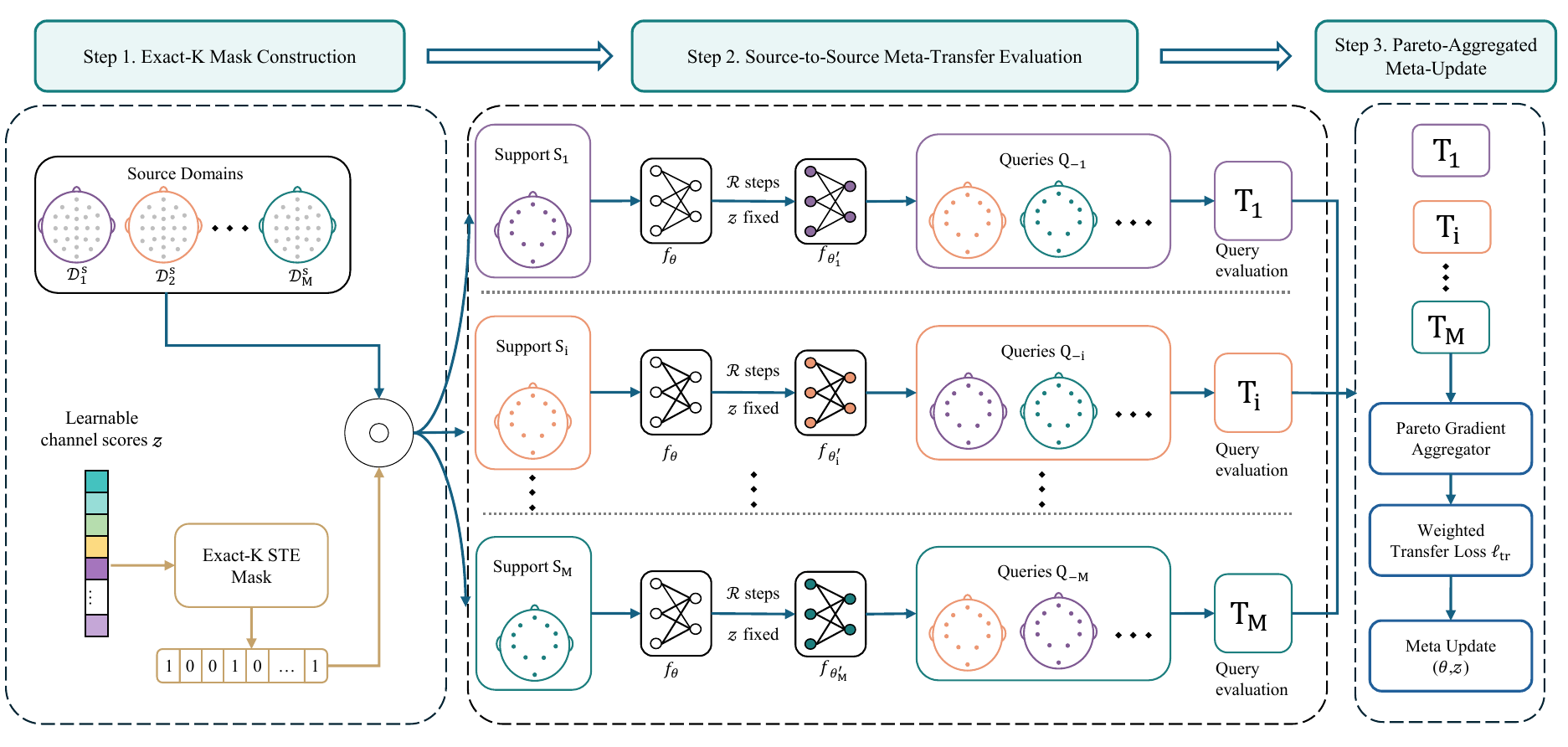}
    \caption{Overview of TACL-DG. A globally shared hard Top-$K$ mask is evaluated through source-to-source meta-transfer tasks, whose objectives are coordinated by Pareto gradient aggregation to jointly optimize the predictor and channel scores.}
    \label{fig:method_overview}
\end{figure*}

This section presents our proposed TACL-DG, which learns a fixed $K$-channel sensing interface from full-channel source recordings for deployment on unseen subjects. As illustrated in Figure~\ref{fig:method_overview}, TACL-DG evaluates a globally shared hard Top-$K$ mask through source-to-source meta-transfer episodes and coordinates the resulting subject-conditioned objectives via Pareto gradient aggregation. This sparse transfer signal is complemented by a training-only full-channel classification loss that directly supervises the global predictor. Once training is complete, the learned mask is fixed and used to instantiate a structurally sparse predictor for target-subject inference.

\subsection{Problem Formulation}

Let $\mathcal{D}^{s}=\{\mathcal{D}^{s}_{i}\}_{i=1}^{N}$ denote the labeled domains collected from $N$ source subjects, where each subject constitutes an individual domain. The $i$-th source domain is given by $\mathcal{D}^{s}_{i}=\{(\mathbf{x}^{s}_{ij},y^{s}_{ij})\}_{j=1}^{n_i}$, where $\mathbf{x}^{s}_{ij}\in\mathbb{R}^{C\times d}$ contains $C$ EEG channels with $d$ features per channel, and $y^{s}_{ij}\in\{1,\ldots,L\}$ is the corresponding emotion label. Here, $L$ denotes the total number of emotion classes. The source domains share the same channel and label spaces but may follow different joint distributions.

Under exact-budget domain generalization, deployment on the unseen target subject is restricted to exactly $K<C$ channels. Using only the full-channel recordings from the source domains $\mathcal{D}^{s}$, we aim to learn a predictor $f_{\boldsymbol{\theta}}$ together with a globally shared binary channel mask
\begin{equation}
    \mathbf{m}\in\mathcal{M}_{K}
    =
    \left\{
        \mathbf{m}\in\{0,1\}^{C}
        \mid \|\mathbf{m}\|_{0}=K
    \right\}.
\end{equation}

After training, the learned mask $\mathbf{m}^{*}$ determines the fixed channel subset
\begin{equation}
    \mathcal{I}^{*}
    =
    \{c\mid m^{*}_{c}=1\},
    \qquad |\mathcal{I}^{*}|=K.
\end{equation}
At deployment, only the channels indexed by $\mathcal{I}^{*}$ are acquired from the unseen target subject, yielding $\mathbf{x}^{t}_{\mathcal{I}^{*}}\in\mathbb{R}^{K\times d}$. The trained predictor is accordingly converted into a structurally sparse predictor $f_{\boldsymbol{\theta}^{*}_{\mathcal{I}^{*}}}:\mathbb{R}^{K\times d}\rightarrow\mathbb{R}^{L}$ that operates directly on this input.

\subsection{Exact-Budget Channel Learning}

Direct optimization over the discrete feasible set $\mathcal{M}_{K}$ is not amenable to gradient-based learning. TACL-DG therefore parameterizes channel selection using a globally shared score vector $\mathbf{z}\in\mathbb{R}^{C}$, where $z_c$ represents the relative selection preference for channel $c$. The scores are shared across source domains and meta-transfer tasks, thereby inducing a common channel subset rather than subject-specific configurations. Let $\mathcal{I}_{K}(\mathbf{z})$ denote the indices of the $K$ largest scores. The corresponding hard Top-$K$ mask is defined as
\begin{equation}
\begin{aligned}
    \mathcal{I}_{K}(\mathbf{z})
    &=\operatorname{TopK}(\mathbf{z},K),\\
    h_c(\mathbf{z})
    &=
    \begin{cases}
        1, & c\in\mathcal{I}_{K}(\mathbf{z}),\\
        0, & \text{otherwise},
    \end{cases}
    \qquad c=1,\ldots,C.
\end{aligned}
\end{equation}
By construction, $\mathbf{h}(\mathbf{z})\in\mathcal{M}_{K}$, so exactly $K$ channels are active in each sparse forward pass.

Although the hard Top-$K$ operator satisfies the cardinality constraint exactly, it is non-differentiable with respect to $\mathbf{z}$. We therefore employ a straight-through estimator~\cite{bengio2013estimating} to propagate task gradients to the channel scores. Specifically, we compute a continuous surrogate gate as $\mathbf{s}=\sigma(\mathbf{z})$ and construct the training-time mask as
\begin{equation}
    \widetilde{\mathbf{m}}
    =
    \mathbf{s}
    +
    \operatorname{stopgrad}
    \left(\mathbf{h}(\mathbf{z})-\mathbf{s}\right).
\end{equation}
The $\operatorname{stopgrad}(\cdot)$ operator preserves its argument in the forward pass while blocking its gradient during backpropagation. Consequently, $\widetilde{\mathbf{m}}=\mathbf{h}(\mathbf{z})$ in the forward pass, whereas its gradient with respect to $\mathbf{z}$ is inherited from $\mathbf{s}$. With $\widetilde{\mathbf{m}}$ broadcast along the feature dimension, $\mathbf{x}\odot\widetilde{\mathbf{m}}$ retains the original input shape while activating exactly $K$ channel rows. Within each source-to-source meta-transfer task, the same globally shared hard mask is applied to the support and query computations, allowing the subsequent transfer objectives to optimize $\mathbf{z}$ according to the cross-subject utility of a common $K$-channel subset.

\subsection{Transferability-Aware Source-to-Source Learning}

To optimize the channel scores for cross-subject transfer, we construct episodic source-to-source tasks following the meta-learning formulation of MLDG~\cite{li2018learning,finn2017model}. At each meta-iteration, we sample a domain index set $\mathcal{B}\subseteq\{1,\ldots,N\}$ with $|\mathcal{B}|=M$ and draw a support batch $\mathcal{S}_i$ and a query batch $\mathcal{Q}_i$ from each domain $i\in\mathcal{B}$. Each sampled domain serves in turn as the adaptation domain, while the other domains evaluate transfer from the adapted predictor. This produces one meta-transfer task per adaptation domain:
\begin{equation}
    \mathcal{E}_i
    =
    \left(\mathcal{S}_i,\mathcal{Q}_{-i}\right),
    \qquad
    \mathcal{Q}_{-i}
    =
    \left\{\mathcal{Q}_j
    \mid j\in\mathcal{B}\setminus\{i\}\right\}.
\end{equation}

Within task $\mathcal{E}_i$, the predictor is adapted on $\mathcal{S}_i$ under the current globally shared hard mask. We define the corresponding adaptation loss as
\begin{equation}
    \mathcal{L}^{\mathrm{adp}}_i
    (\boldsymbol{\theta},\mathbf{z})
    =
    \frac{1}{|\mathcal{S}_i|}
    \sum_{(\mathbf{x},y)\in\mathcal{S}_i}
    \ell_{\mathrm{CE}}
    \left(
        f_{\boldsymbol{\theta}}
        \left(\mathbf{x}\odot
        \widetilde{\mathbf{m}}(\mathbf{z})\right),
        y
    \right),
\end{equation}
where $\ell_{\mathrm{CE}}$ denotes the cross-entropy loss. Starting from the global predictor parameters, $R$ inner-loop updates are performed as
\begin{equation}
\begin{aligned}
    \boldsymbol{\theta}^{(0)}_i
    &=\boldsymbol{\theta},\\
    \boldsymbol{\theta}^{(r+1)}_i
    &=
    \boldsymbol{\theta}^{(r)}_i
    -
    \eta\nabla_{\boldsymbol{\theta}^{(r)}_i}
    \mathcal{L}^{\mathrm{adp}}_i
    \left(\boldsymbol{\theta}^{(r)}_i,\mathbf{z}\right),
\end{aligned}
\end{equation}
for $r=0,\ldots,R-1$, where $\eta$ is the inner-loop learning rate. Only the predictor parameters are updated in the inner loop; $\mathbf{z}$ is not adapted separately for individual tasks and remains a shared outer-loop parameter.

The adapted predictor is then evaluated on the query batch from every other sampled domain. For $j\in\mathcal{B}\setminus\{i\}$, the directed transfer loss from adaptation domain $i$ to evaluation domain $j$ is
\begin{equation}
    \mathcal{L}^{\mathrm{tr}}_{i\rightarrow j}
    =
    \frac{1}{|\mathcal{Q}_j|}
    \sum_{(\mathbf{x},y)\in\mathcal{Q}_j}
    \ell_{\mathrm{CE}}
    \left(
        f_{\boldsymbol{\theta}^{(R)}_i}
        \left(\mathbf{x}\odot
        \widetilde{\mathbf{m}}(\mathbf{z})\right),
        y
    \right).
\end{equation}
The transfer losses associated with adaptation domain $i$ are averaged to obtain
\begin{equation}
    \mathcal{T}_i
    =
    \frac{1}{M-1}
    \sum_{j\in\mathcal{B}\setminus\{i\}}
    \mathcal{L}^{\mathrm{tr}}_{i\rightarrow j}.
\end{equation}
Each meta-iteration therefore yields $M$ adaptation-conditioned objectives $\{\mathcal{T}_i\}_{i\in\mathcal{B}}$. These objectives jointly supervise the predictor and channel scores through transfer performance across source subjects.
\subsection{Pareto Gradient Aggregation}

Each transfer objective $\mathcal{T}_i$ measures the average query loss obtained after adapting the predictor to source subject $i$ under the globally shared $K$-channel mask. Because EEG distributions vary across subjects, the inner loop produces subject-dependent parameter trajectories $\boldsymbol{\theta}^{(R)}_i$. The same channel configuration may therefore exhibit different transfer behavior across adaptation subjects, such that an update that improves one objective may be ineffective or detrimental for another. Uniform averaging assigns identical importance to all objectives but does not explicitly account for these interactions~\cite{yu2020gradient,liu2021conflict}.

We therefore treat the $M$ adaptation-conditioned objectives as a multi-objective optimization problem over the predictor parameters and channel scores:
\begin{equation}
    \min_{\boldsymbol{\theta},\mathbf{z}}\;
    \mathbf{T}(\boldsymbol{\theta},\mathbf{z})
    =
    \left[
        \mathcal{T}_i(\boldsymbol{\theta},\mathbf{z})
    \right]_{i\in\mathcal{B}}.
\end{equation}
The multi-objective formulation seeks a Pareto-stationary solution, at which no common descent direction exists for all transfer objectives. To this end, we employ the Multiple Gradient Descent Algorithm (MGDA)~\cite{desideri2012multiple}, which adaptively determines the aggregation weights from the local geometry of the objective gradients.

For each objective, we compute
\begin{equation}
    \mathbf{g}_i
    =
    \nabla_{(\boldsymbol{\theta},\mathbf{z})}
    \mathcal{T}_i(\boldsymbol{\theta},\mathbf{z}),
    \qquad i\in\mathcal{B}.
\end{equation}
These gradients characterize how the shared predictor and channel scores affect transfer after adaptation to different source subjects. We construct the Gram matrix $\mathbf{G}\in\mathbb{R}^{M\times M}$ with entries $G_{ij}=\mathbf{g}_i^{\top}\mathbf{g}_j$. A negative entry indicates locally conflicting descent directions, whereas a positive entry indicates local compatibility.

MGDA searches for the convex combination of objective gradients that is closest to the origin:
\begin{equation}
    \boldsymbol{\alpha}^{*}
    =
    \arg\min_{\boldsymbol{\alpha}\in\Delta^{M-1}}
    \left\|
        \sum_{i\in\mathcal{B}}\alpha_i\mathbf{g}_i
    \right\|_2^2
    =
    \arg\min_{\boldsymbol{\alpha}\in\Delta^{M-1}}
    \boldsymbol{\alpha}^{\top}
    \mathbf{G}
    \boldsymbol{\alpha},
    \label{eq:mgda_qp}
\end{equation}
where $\Delta^{M-1}=\{\boldsymbol{\alpha}\geq\mathbf{0}\mid\mathbf{1}^{\top}\boldsymbol{\alpha}=1\}$ is the probability simplex. Let $\overline{\mathbf{g}}^{*}=\sum_{i\in\mathcal{B}}\alpha_i^{*}\mathbf{g}_i$ denote the resulting aggregate gradient. The simplex constraint places $\overline{\mathbf{g}}^{*}$ in the convex hull of the objective gradients, and the optimality condition of the minimum-norm problem gives $\mathbf{g}_i^{\top}\overline{\mathbf{g}}^{*}\geq\|\overline{\mathbf{g}}^{*}\|_2^2$ for every $i\in\mathcal{B}$. If $\overline{\mathbf{g}}^{*}=\mathbf{0}$, the origin lies in this convex hull, satisfying the first-order condition for Pareto stationarity. Otherwise, $\mathbf{g}_i^{\top}(-\overline{\mathbf{g}}^{*})<0$ for every objective, so $-\overline{\mathbf{g}}^{*}$ provides a common descent direction. MGDA therefore either identifies an update that decreases all sampled objectives to first order or reaches a Pareto-stationary point. Following~\cite{sener2018multi}, we solve the quadratic problem using the Frank--Wolfe procedure detailed in Appendix~A.

Using the optimized coefficients, which are detached and treated as constants during the outer update, we define the coordinated transfer loss as
\begin{equation}
    \mathcal{L}_{\mathrm{tr}}
    =
    \sum_{i\in\mathcal{B}}
    \alpha_i^{*}\mathcal{T}_i.
\end{equation}

\subsection{Overall Training Objective}

The transfer objective trains the predictor through adaptation-conditioned $K$-channel support and query computations. To additionally exploit the complementary supervision available in full-channel source recordings, we introduce a training-only classification loss over the support sets:
\begin{equation}
    \mathcal{L}_{\mathrm{sup}}(\boldsymbol{\theta})
    =\frac{1}{M}
    \sum_{i\in\mathcal{B}}
    \frac{1}{|\mathcal{S}_i|}
    \sum_{(\mathbf{x},y)\in\mathcal{S}_i}
    \ell_{\mathrm{CE}}\!\left(
        f_{\boldsymbol{\theta}}(\mathbf{x}),y
    \right).
\end{equation}
This objective is evaluated at the global parameters $\boldsymbol{\theta}$ and provides direct within-domain supervision for the shared predictor.

The overall training objective is defined as
\begin{equation}
    \mathcal{L}_{\mathrm{overall}}(\boldsymbol{\theta},\mathbf{z})
    =
    \mathcal{L}_{\mathrm{sup}}(\boldsymbol{\theta})
    +
    \mathcal{L}_{\mathrm{tr}}(\boldsymbol{\theta},\mathbf{z}).
\end{equation}
The former updates only $\boldsymbol{\theta}$, whereas the latter jointly optimizes $\boldsymbol{\theta}$ and the channel scores $\mathbf{z}$. Consequently, the shared predictor receives both direct source-domain supervision and cross-subject transfer supervision, while channel selection is governed exclusively by transferability under the exact budget.

\begin{table*}[t]
    \centering
    \begin{tabular}{lcccc}
        \toprule
        \textbf{Method} & \textbf{SEED} & \textbf{SEED-IV} & \textbf{DEAP-A} & \textbf{DEAP-V} \\
        \midrule
        MLP          & $81.18\pm6.38$ & $64.22\pm12.19$ & $63.02\pm7.31$ & $63.71\pm7.99$ \\
        DGDANN       & $82.27\pm5.99$ & $67.25\pm11.51$ & $64.75\pm7.95$ & $67.22\pm6.55$ \\
        DResNet      & $83.36\pm4.58$ & $72.47\pm10.45$ & $71.29\pm7.25$ & $68.55\pm4.89$ \\
        GMSS         & $86.52\pm6.22$ & $73.48\pm7.41$  & --              & -- \\
        CLISA        & $86.40\pm6.40$ & --               & --              & -- \\
        MAS-DGAT-Net & $80.02\pm5.79$ & $70.22\pm9.12$  & $64.76\pm5.02$ & $62.86\pm5.34$ \\
        DMMR         & $88.27\pm5.62$ & $72.70\pm8.01$  & --              & -- \\
        RSM-CoDG     & $86.35\pm7.17$ & $71.59\pm9.78$  & --              & -- \\
        \midrule
        \textbf{TACL-DG} & $\mathbf{89.60\pm3.12}$ & $\mathbf{74.54\pm7.43}$ & $\mathbf{74.19\pm6.79}$ & $\mathbf{71.90\pm5.71}$ \\
        \bottomrule
    \end{tabular}%
    \caption{Accuracy (\%) comparison of TACL-DG and existing methods on SEED, SEED-IV, DEAP-A, and DEAP-V.}
    \label{tab:main_results}
\end{table*}

\subsection{Sparse Target-Subject Inference}

After training, we instantiate $\mathbf{m}^{*}=\mathbf{h}(\mathbf{z}^{*})$ and fix the resulting channel set $\mathcal{I}^{*}=\mathcal{I}_{K}(\mathbf{z}^{*})$ before target-subject inference. At deployment, a target sample is acquired directly as $\mathbf{x}^{t}_{\mathcal{I}^{*}}\in\mathbb{R}^{K\times d}$, so unselected channels need not be measured or supplied to the predictor.

To instantiate a structurally sparse predictor, let $\mathbf{W}^{(1)}\in\mathbb{R}^{H\times Cd}$ denote the first-layer weight matrix acting on the vectorized input. We partition it by channel as $\mathbf{W}^{(1)}=[\mathbf{W}^{(1)}_{1},\ldots,\mathbf{W}^{(1)}_{C}]$, where $\mathbf{W}^{(1)}_{c}\in\mathbb{R}^{H\times d}$. Writing the selected indices as $i^{*}_{1}<\cdots<i^{*}_{K}$, we retain only the corresponding blocks:
\begin{equation}
    \mathbf{W}^{(1)}_{\mathcal{I}^{*}}
    =
    [\mathbf{W}^{(1)}_{i^{*}_{1}},\ldots,
     \mathbf{W}^{(1)}_{i^{*}_{K}}]
    \in\mathbb{R}^{H\times Kd}.
\end{equation}
Let $\boldsymbol{\theta}^{*}_{\mathcal{I}^{*}}$ denote the resulting parameters, with the first-layer bias and all subsequent layers inherited from $\boldsymbol{\theta}^{*}$. When the selected channels are arranged in the same order, the resulting sparse predictor is functionally equivalent to applying the learned hard mask to the full predictor:
\begin{equation}
    f_{\boldsymbol{\theta}^{*}_{\mathcal{I}^{*}}}
    (\mathbf{x}^{t}_{\mathcal{I}^{*}})
    =
    f_{\boldsymbol{\theta}^{*}}
    (\mathbf{x}^{t}\odot\mathbf{h}(\mathbf{z}^{*})).
\end{equation}
This conversion requires no retraining and removes $H(C-K)d$ first-layer weights. The target prediction is then obtained as $\widehat{y}^{t}=\arg\max[f_{\boldsymbol{\theta}^{*}_{\mathcal{I}^{*}}}(\mathbf{x}^{t}_{\mathcal{I}^{*}})]$.

\section{Experiments}

\subsection{Datasets}

We evaluate TACL-DG on three public EEG emotion datasets: SEED~\cite{zheng2015investigating}, SEED-IV~\cite{zheng2019emotionmeter}, and DEAP~\cite{koelstra2011deap}.

SEED and SEED-IV contain 62-channel EEG recordings from 15 subjects across three sessions. Following prior work~\cite{zhao2021plug,wang2024dmmr}, we use the provided differential entropy (DE) features from the first session. SEED comprises 15 trials associated with negative, neutral, and positive emotions, whereas SEED-IV comprises 24 trials covering neutral, sad, fear, and happy emotions. The five-band DE features from 62 channels yield a 310-dimensional feature vector for each sample.

DEAP contains 32-channel EEG recordings from 32 subjects, each of whom viewed 40 one-minute music videos. We construct two binary recognition tasks based on the self-reported arousal and valence ratings, denoted by DEAP-A and DEAP-V, respectively. Ratings greater than or equal to 5 are assigned to the high class, and the remaining ratings to the low class. The stimulus recordings are segmented into non-overlapping 1-second windows, from which DE features are extracted over five frequency bands. The five-band DE features from 32 channels yield a 160-dimensional feature vector for each sample.

\subsection{Implementation Details}

To ensure a fair comparison with existing methods, we follow established experimental protocols~\cite{zhao2021plug,wang2024dmmr}. We adopt leave-one-subject-out (LOSO) cross-validation, treating each subject in turn as the target domain and the remaining subjects as source domains. We report the mean accuracy and standard deviation across all target subjects.

Regarding model hyperparameters, the predictor consists of four fully connected layers, with all three intermediate dimensions set to 64. A fixed budget of 12 channels is used for all tasks. The model is trained using RMSprop with a learning rate of $1\mathrm{e}{-3}$, weight decay of $1\mathrm{e}{-5}$, and a batch size of 96. At each meta-iteration, three source domains are sampled, and the predictor is adapted for 1 inner-loop step with a learning rate of $1\mathrm{e}{-3}$ using second-order meta-gradients. The maximum number of Frank--Wolfe iterations and the convergence tolerance are set to 50 and $1\mathrm{e}{-6}$, respectively. To ensure reproducibility, the random seed is fixed to 20. Additional implementation details are provided in the code repository.

\subsection{Main Results}

We compare TACL-DG with an MLP baseline and representative methods for cross-subject EEG domain generalization. DGDANN and DResNet employ adversarial learning~\cite{ma2019reducing}; GMSS~\cite{li2022gmss} and CLISA~\cite{shen2022contrastive} learn transferable representations through self-supervised and contrastive objectives; MAS-DGAT-Net~\cite{liu2024mas} models spatial dependencies with dynamic graph attention; and DMMR~\cite{wang2024dmmr} and RSM-CoDG~\cite{wu2026region} improve generalization through reconstruction and collaborative learning, respectively.

As shown in Table~\ref{tab:main_results}, TACL-DG achieves the highest mean accuracy across all four tasks. Its consistent performance across datasets with different electrode configurations and label spaces supports the effectiveness of the proposed method under cross-subject settings. Notably, these results are obtained using a fixed 12-channel subset at deployment, indicating that effective cross-subject recognition can be maintained under a substantially reduced acquisition budget. To complement the accuracy-based evaluation, Appendix~B reports macro-F1 and Cohen's $\kappa$ for TACL-DG, while Appendix~C evaluates robustness across random seeds.

\subsection{Ablation Study}
We conduct ablation experiments on SEED and SEED-IV to examine the contributions of the training components and compare alternative channel-learning strategies. The component and channel-learning results are summarized in Table~\ref{tab:ablation_results}. 

\begin{table}[t]
    \centering
    \small
    \begin{tabular}{lcc}
        \toprule
        \textbf{Method} & \textbf{SEED} & \textbf{SEED-IV} \\
        \midrule
        \multicolumn{3}{l}{\textit{Component Ablations}} \\
        \midrule
        w/o Meta-Learning      & $82.94\pm7.09$  & $68.38\pm10.48$ \\
        w/o Global Support     & $84.03\pm6.91$  & $64.33\pm11.38$ \\
        w/o Pareto Aggregation & $88.03\pm3.19$  & $73.11\pm9.85$ \\
        \midrule
        \multicolumn{3}{l}{\textit{Channel-Learning Strategies}} \\
        \midrule
        Full-Channel Input  & $83.61\pm6.03$  & $66.89\pm11.42$ \\
        Random Top-$K$      & $79.73\pm4.25$  & $65.54\pm9.88$ \\
        Soft Channel Gating & $79.80\pm6.18$  & $64.77\pm11.90$ \\
        \midrule
        \textbf{TACL-DG} & $\mathbf{89.60\pm3.12}$ & $\mathbf{74.54\pm7.43}$ \\
        \bottomrule
    \end{tabular}
    \caption{Ablation studies on SEED and SEED-IV (\%).}
    \label{tab:ablation_results}
\end{table}

\noindent\textbf{Component ablations.}
We evaluate three variants of TACL-DG. ``w/o Meta-Learning'' removes the inner-loop adaptation and instead optimizes the full-channel and sparse-channel objectives directly on pooled source batches; ``w/o Global Support'' removes the full-channel support objective, leaving the predictor and channel scores to be learned solely from the episodic transfer objectives; ``w/o Pareto Aggregation'' replaces the MGDA-derived coefficients with uniform weights.

Removing either meta-learning or global support supervision leads to substantial performance degradation on both datasets. The former result supports the use of adaptation-conditioned source-to-source tasks for assessing channel utility under simulated subject shift, while the latter highlights the importance of full-channel source supervision for learning a stable shared predictor. Uniform aggregation also results in consistently lower performance, although the degradation is less pronounced. This indicates that Pareto aggregation provides a complementary benefit by coordinating the transfer objectives induced by different adaptation subjects.

\noindent\textbf{Channel-learning strategies.}
We further compare TACL-DG with three alternative channel-learning strategies. ``Full-Channel Input'' removes channel selection and retains all electrodes. ``Random Top-$K$'' uses a fixed randomly selected subset, providing an unoptimized counterpart under the same deployment cardinality. ``Soft Channel Gating'' learns continuous sigmoid gates and converts them into a hard Top-$K$ subset only at inference. In contrast, TACL-DG evaluates its sparse training branches under a discrete hard Top-$K$ structure through the STE.

TACL-DG consistently outperforms all three alternatives on both datasets. Its advantage over Full-Channel Input indicates that retaining all available electrodes does not necessarily improve cross-subject recognition under the evaluated setting. The comparison with Random Top-$K$ demonstrates the benefit of optimizing the channel subset rather than relying on dimensionality reduction alone. The inferior performance of Soft Channel Gating further supports evaluating the sparse predictor under a hard cardinality constraint during optimization. Collectively, these results attribute the observed gains to transferability-aware channel learning under the prescribed deployment budget.

\subsection{Effect of Channel Budget and Model Complexity}
\begin{figure}[t]
\centering
\includegraphics[width=\linewidth]{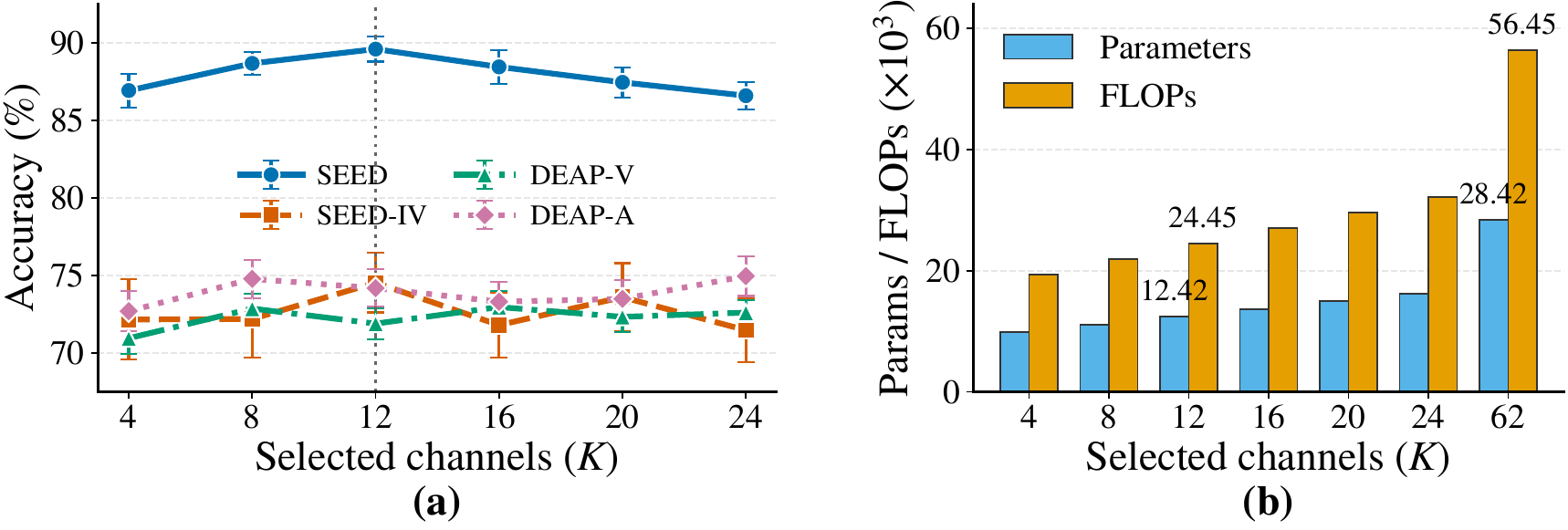}
\caption{Effects of the channel budget $K$ on recognition performance and deployment complexity. (a) Mean accuracy on SEED, SEED-IV, DEAP-A, and DEAP-V under different channel budgets. (b) Numbers of parameters and FLOPs of the physically pruned deployment model under the 62-channel input configuration.}
\label{fig}
\end{figure}

We investigate the sensitivity of TACL-DG to the channel budget while keeping all other experimental settings fixed. As shown in Figure~\ref{fig}(a), recognition performance varies non-monotonically across all four tasks. SEED and SEED-IV improve as $K$ increases to 12 and generally deteriorate when additional channels are retained. The two DEAP tasks exhibit comparatively flatter but task-dependent variations, remaining competitive over several channel budgets. These results indicate that the marginal utility of additional electrodes depends on the recognition task and that increasing the acquisition budget does not necessarily improve cross-subject generalization.

Figure~\ref{fig}(b) further quantifies the deployment complexity under the 62-channel input configuration. Physical input-layer pruning removes both the unselected input dimensions and their associated model parameters, causing the parameter count and FLOPs to increase approximately linearly with $K$. At $K=12$, the deployment model retains only $19.35\%$ of the available channels while reducing the parameter count and FLOPs by $56.30\%$ and $56.69\%$, respectively, relative to the full-channel model. Overall, the analysis shows that the prespecified budget $K=12$ provides consistently competitive performance across all four tasks while supporting a compact sensing configuration and reduced deployment complexity.

\subsection{Analysis of the Learned Channel Subset}

We conduct a two-stage evaluation on SEED to determine whether the learned subset remains useful beyond the predictor used during channel learning. For each LOSO fold, TACL-DG, attention-based selection~\cite{bai2025eeg}, ReliefF~\cite{zhang2016relieff}, and NMI~\cite{wang2019channel} are fitted exclusively on the source subjects to identify a 12-channel subset. The resulting subset is fixed within that fold. MLP, DGDANN, DResNet, and TACL-DG are then retrained from scratch on the source subjects using the corresponding subset and evaluated on the held-out target subject. The full-channel condition follows the same training and evaluation procedure while retaining all 62 electrodes. This separation between subset discovery and predictor training isolates the utility of the selected input structure from the parameters learned during channel selection.

\begin{figure}[t]
\centering
\includegraphics[width=\linewidth]{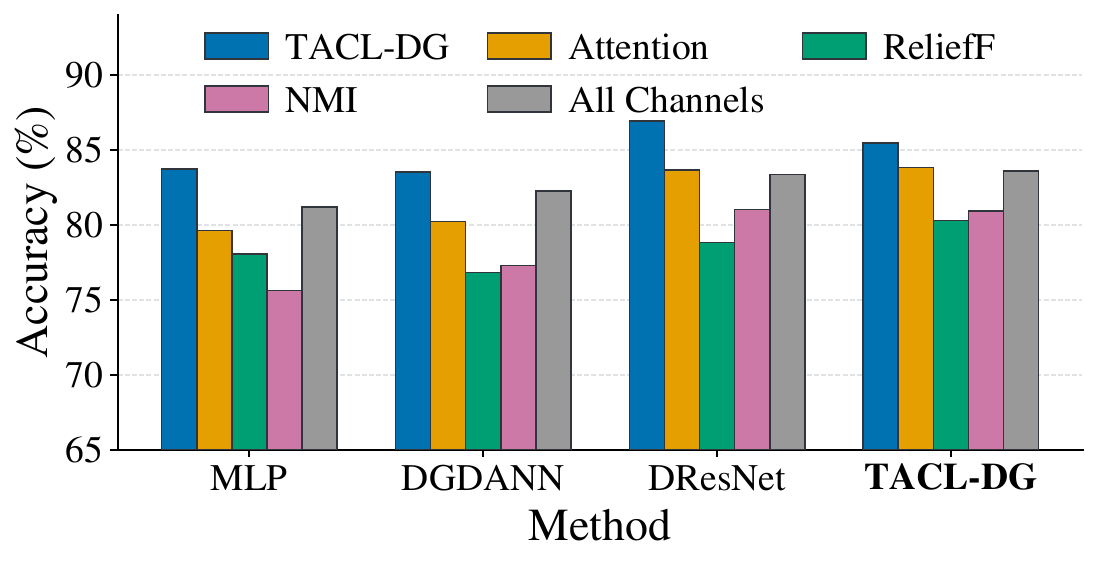}
\caption{Two-stage evaluation of channel subsets on SEED. Each selection strategy first identifies a fixed 12-channel subset, after which each predictor is retrained from scratch using only the selected channels. The All channels condition retains all 62 electrodes.}
\label{fig:subset_transfer}
\end{figure}

As shown in Figure~\ref{fig:subset_transfer}, the subset identified by TACL-DG achieves the highest mean accuracy for every evaluated predictor and consistently exceeds the corresponding full-channel condition. Its advantage also persists for MLP, DGDANN, and DResNet, which are trained independently of the TACL-DG channel-learning process. By contrast, the attention-, ReliefF-, and NMI-based subsets yield less consistent performance across predictors. These results indicate that transferability-aware channel learning identifies a compact input structure whose utility extends across different recognition models, rather than relying solely on model-specific co-adaptation between the selector and predictor.

\begin{figure}[t]
\centering
\includegraphics[width=\linewidth]{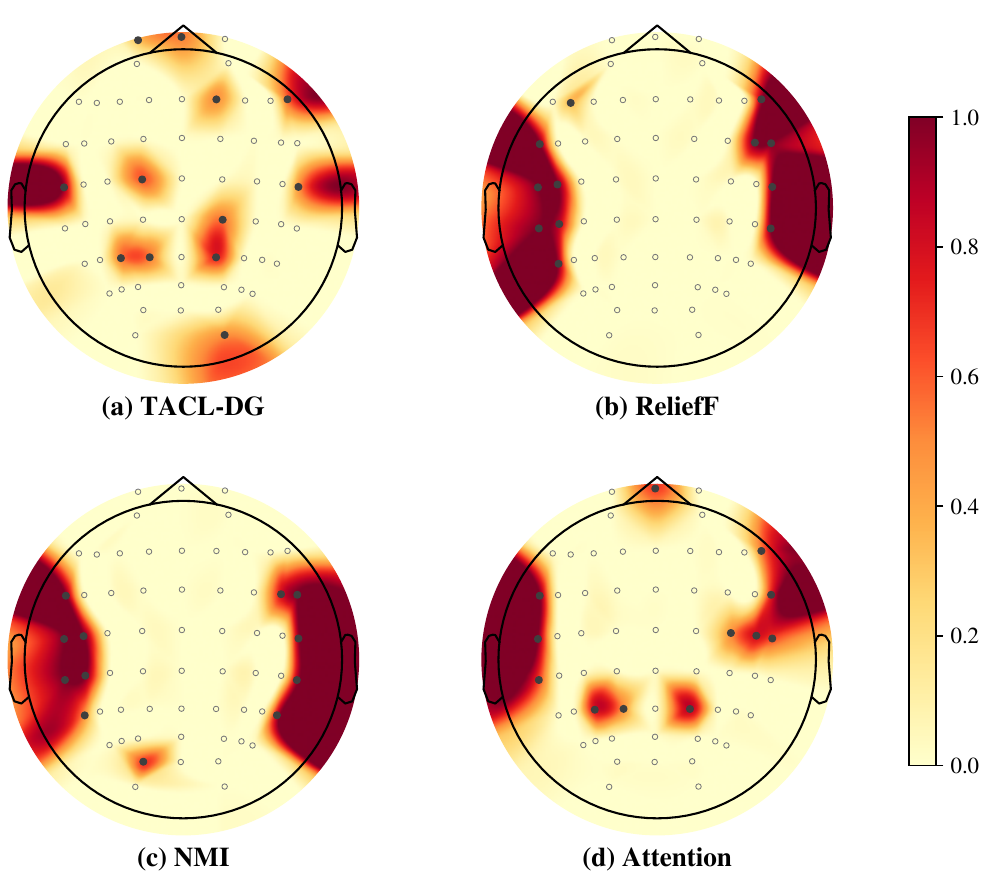}
\caption{Channel-selection frequency across 15 LOSO folds on SEED. Color denotes the proportion of folds in which each electrode belongs to the selected 12-channel subset.}
\label{fig:selection_frequency}
\end{figure}

Figure~\ref{fig:selection_frequency} shows that ReliefF, NMI, and attention-based selection favor lateral temporal electrodes, while TACL-DG also covers frontal, central, and parietal sites. Affective appraisal and regulation interact with sensory processing and attention~\cite{pessoa2008relationship}. For audiovisual stimuli, frontal channels may reflect appraisal, while temporal and parietal channels may capture sensory cues~\cite{niaki2025bipartite}. Complementary regional cues may aid cross-subject transfer (Figure~\ref{fig:subset_transfer}); To further discuss the stability of channel selection, we examine in Appendix~E how the selected subsets differ across datasets and how consistent they are across random seeds and LOSO folds.

\section{Conclusion}

In this work, we formulated cross-subject EEG emotion recognition under a strict acquisition constraint as exact-budget domain generalization and introduced TACL-DG to jointly learn a generalizable predictor and a fixed $K$-channel subset exclusively from source subjects. TACL-DG combines full-channel source supervision with source-to-source meta-transfer under an STE-optimized hard Top-$K$ mask, while Pareto gradient aggregation coordinates the transfer objectives induced by different adaptation subjects. Across three datasets, TACL-DG achieves competitive recognition accuracy using a fixed 12-channel subset. The ablation and cross-model analyses further support the contribution of transferability-aware subset learning, while physical pruning reduces both model parameters and FLOPs by approximately 56\% under the 62-channel configuration. These results demonstrate the value of jointly optimizing the predictor and its deployment input structure. 

\section*{Acknowledgments}

This work is supported in part by the National Natural Science Foundation of China under Grants 62374121 and 61974109, and in part by the Fundamental Research Funds for the Central Universities and the Postgraduate Innovation Fund of Xidian University under Grant~YJSJ26014.

\bibliography{aaai2027}

% Check whether the conference requires a reproducibility checklist to be included in the paper.
% If so, you can uncomment the following line and ajust the path to include it.
% \input{ReproducibilityChecklist.tex}
\clearpage
\setcounter{secnumdepth}{3}
\setcounter{subsection}{0}
\renewcommand{\thesubsection}{\Alph{subsection}.}
\renewcommand{\thesubsubsection}{\Alph{subsection}.\arabic{subsubsection}}
% Number appendix subsubsections using their own counter and display headings.
\makeatletter
\renewcommand{\subsubsection}{\@startsection{subsubsection}{3}{\z@}{-6pt plus -2pt minus -1pt}{3pt plus 2pt minus 1pt}{\normalsize\bfseries\raggedright}}
\makeatother
\input{appendix.tex}

\end{document}

%% file: appendix.tex
\section*{Appendix}
\subsection{Frank--Wolfe Solver for MGDA}
\label{app:frank-wolfe}

At each meta-iteration, the Gram matrix $\mathbf{G}$ is fixed while solving the simplex-constrained quadratic problem introduced in the main paper. We initialize the coefficients uniformly as $\boldsymbol{\alpha}^{(0)}=\frac{1}{M}\mathbf{1}$. At iteration $r$, let
\begin{equation}
    \mathbf{u}^{(r)}
    =
    \mathbf{G}\boldsymbol{\alpha}^{(r)}.
\end{equation}
The Frank--Wolfe linear minimization oracle selects a vertex of the probability simplex:
\begin{equation}
    q_r
    =
    \arg\min_{i\in\mathcal{B}}u_i^{(r)},
    \qquad
    \mathbf{d}^{(r)}
    =
    \mathbf{e}_{q_r}-\boldsymbol{\alpha}^{(r)},
\end{equation}
where $\mathbf{e}_{q_r}$ is the one-hot vector associated with objective $q_r$. The corresponding Frank--Wolfe gap is
\begin{equation}
    \delta_r
    =
    \bigl(\boldsymbol{\alpha}^{(r)}\bigr)^{\top}
    \mathbf{u}^{(r)}
    -
    u_{q_r}^{(r)}
    =
    -\bigl(\mathbf{d}^{(r)}\bigr)^{\top}
    \mathbf{G}\boldsymbol{\alpha}^{(r)}.
\end{equation}
When $\delta_r\leq\epsilon$, the current coefficients satisfy the prescribed first-order tolerance. Otherwise, exact line search along the feasible segment from $\boldsymbol{\alpha}^{(r)}$ to $\mathbf{e}_{q_r}$ gives
\begin{equation}
    \begin{aligned}
        \eta_r
        &=
        \operatorname{clip}_{[0,1]}
        \left(
            \frac{\delta_r}
            {\bigl(\mathbf{d}^{(r)}\bigr)^{\top}
             \mathbf{G}\mathbf{d}^{(r)}}
        \right),\\
        \boldsymbol{\alpha}^{(r+1)}
        &=
        \boldsymbol{\alpha}^{(r)}
        +
        \eta_r\mathbf{d}^{(r)}.
    \end{aligned}
\end{equation}
Because the update is a convex combination of two points in the simplex, every iterate remains nonnegative and sums to one. The procedure terminates when the Frank--Wolfe gap or the maximum coefficient change is at most $\epsilon$, when the line-search denominator is numerically zero, or when the maximum number of iterations $T_{\mathrm{FW}}$ is reached. We set $\epsilon=10^{-6}$ and $T_{\mathrm{FW}}=50$. Algorithm~\ref{alg:fw-mgda} summarizes the complete procedure.

\begin{algorithm}[t]
    \caption{Frank--Wolfe solver for the MGDA coefficients}
    \label{alg:fw-mgda}
    \begin{algorithmic}[1]
        \REQUIRE Gram matrix $\mathbf{G}$, maximum iterations $T_{\mathrm{FW}}$, tolerance $\epsilon$
        \STATE $\boldsymbol{\alpha}\leftarrow\frac{1}{M}\mathbf{1}$
        \FOR{$r=0,\ldots,T_{\mathrm{FW}}-1$}
            \STATE $\mathbf{u}\leftarrow\mathbf{G}\boldsymbol{\alpha}$
            \STATE $q\leftarrow\arg\min_i u_i$
            \STATE $\delta\leftarrow\boldsymbol{\alpha}^{\top}\mathbf{u}-u_q$
            \IF{$\delta\leq\epsilon$}
                \STATE \textbf{break}
            \ENDIF
            \STATE $\mathbf{d}\leftarrow\mathbf{e}_q-\boldsymbol{\alpha}$
            \STATE $b\leftarrow\mathbf{d}^{\top}\mathbf{G}\mathbf{d}$
            \IF{$b\leq10^{-12}$}
                \STATE \textbf{break}
            \ENDIF
            \STATE $\eta\leftarrow\operatorname{clip}_{[0,1]}(\delta/b)$
            \STATE $\boldsymbol{\alpha}^{+}\leftarrow\boldsymbol{\alpha}+\eta\mathbf{d}$
            \IF{$\|\boldsymbol{\alpha}^{+}-\boldsymbol{\alpha}\|_{\infty}\leq\epsilon$}
                \STATE $\boldsymbol{\alpha}\leftarrow\boldsymbol{\alpha}^{+}$; \textbf{break}
            \ENDIF
            \STATE $\boldsymbol{\alpha}\leftarrow\boldsymbol{\alpha}^{+}$
        \ENDFOR
        \RETURN $\boldsymbol{\alpha}$
    \end{algorithmic}
\end{algorithm}

\subsection{Evaluation under Additional Metrics}
\label{app:additional-metrics}

To complement the accuracy-based evaluation in the main paper, we further assess TACL-DG using macro-F1 and Cohen's $\kappa$. Macro-F1 assigns equal importance to each class, while Cohen's $\kappa$ measures prediction--label agreement after correcting for agreement expected by chance. Table~\ref{tab:additional-metrics} reports the mean and standard deviation across held-out subjects under the same LOSO protocol as the main experiments.

\begin{table}[H]
    \centering
    \small
    \setlength{\tabcolsep}{3.5pt}
    \begin{tabular}{lccc}
        \toprule
        \textbf{Dataset} & \textbf{Accuracy (\%)} & \textbf{Macro-F1} & \textbf{Cohen's $\boldsymbol{\kappa}$} \\
        \midrule
        SEED    & $89.60\pm3.12$ & $0.90\pm0.03$ & $0.8440\pm0.0468$ \\
        SEED-IV & $74.54\pm7.43$ & $0.73\pm0.08$ & $0.6584\pm0.0969$ \\
        DEAP-A  & $74.19\pm6.79$ & $0.66\pm0.09$ & $0.3403\pm0.1528$ \\
        DEAP-V  & $71.90\pm5.71$ & $0.69\pm0.06$ & $0.3877\pm0.1148$ \\
        \bottomrule
    \end{tabular}
    \caption{Performance of TACL-DG under additional evaluation metrics.}
    \label{tab:additional-metrics}
\end{table}

The lower $\kappa$ values on DEAP should be interpreted in light of its chance correction. Specifically, Cohen's $\kappa=(p_o-p_e)/(1-p_e)$ discounts the observed agreement $p_o$ by the expected agreement $p_e$, which is determined by the empirical class and prediction marginals. When either marginal is imbalanced, $p_e$ increases and $\kappa$ can remain modest even when accuracy is comparatively high. The gap between accuracy and macro-F1, particularly on DEAP-A, is also consistent with less balanced class-wise performance. The DEAP results therefore do not contradict the reported accuracy; rather, they provide a stricter view of performance after accounting for chance agreement and variation across classes.

\subsection{Robustness}
\label{app:random-seeds}

To assess sensitivity to stochastic optimization, we repeat the LOSO evaluation using five random seeds with otherwise identical settings. Each seed-specific entry in Table~\ref{tab:random-seeds} is the mean accuracy across held-out subjects, while the final column reports the mean and sample standard deviation across the five seed-level accuracies.

\begin{table}[H]
    \centering
    \scriptsize
    \setlength{\tabcolsep}{2.5pt}
    \resizebox{\columnwidth}{!}{%
    \begin{tabular}{lcccccc}
        \toprule
        \textbf{Dataset} & \textbf{Seed 20} & \textbf{Seed 21} & \textbf{Seed 22}
        & \textbf{Seed 23} & \textbf{Seed 24} & \textbf{Mean$\boldsymbol{\pm}$Std.} \\
        \midrule
        SEED    & 89.60 & 87.90 & 88.17 & 87.62 & 87.72 & $88.20\pm0.81$ \\
        SEED-IV & 74.54 & 73.60 & 75.28 & 73.65 & 73.05 & $74.02\pm0.88$ \\
        DEAP-A  & 74.19 & 73.23 & 73.67 & 73.82 & 73.93 & $73.77\pm0.36$ \\
        DEAP-V  & 71.90 & 73.41 & 73.49 & 73.27 & 73.94 & $73.20\pm0.77$ \\
        \bottomrule
    \end{tabular}%
    }
    \caption{Accuracy (\%) of TACL-DG across five random seeds.}
    \label{tab:random-seeds}
\end{table}

The small across-seed standard deviations indicate that TACL-DG remains stable across random initializations and source-domain sampling sequences.

\subsection{Parameter Sensitivity Analysis}
\label{app:parameter-sensitivity}

\begin{figure}[H]
    \centering
    \includegraphics[width=\columnwidth]{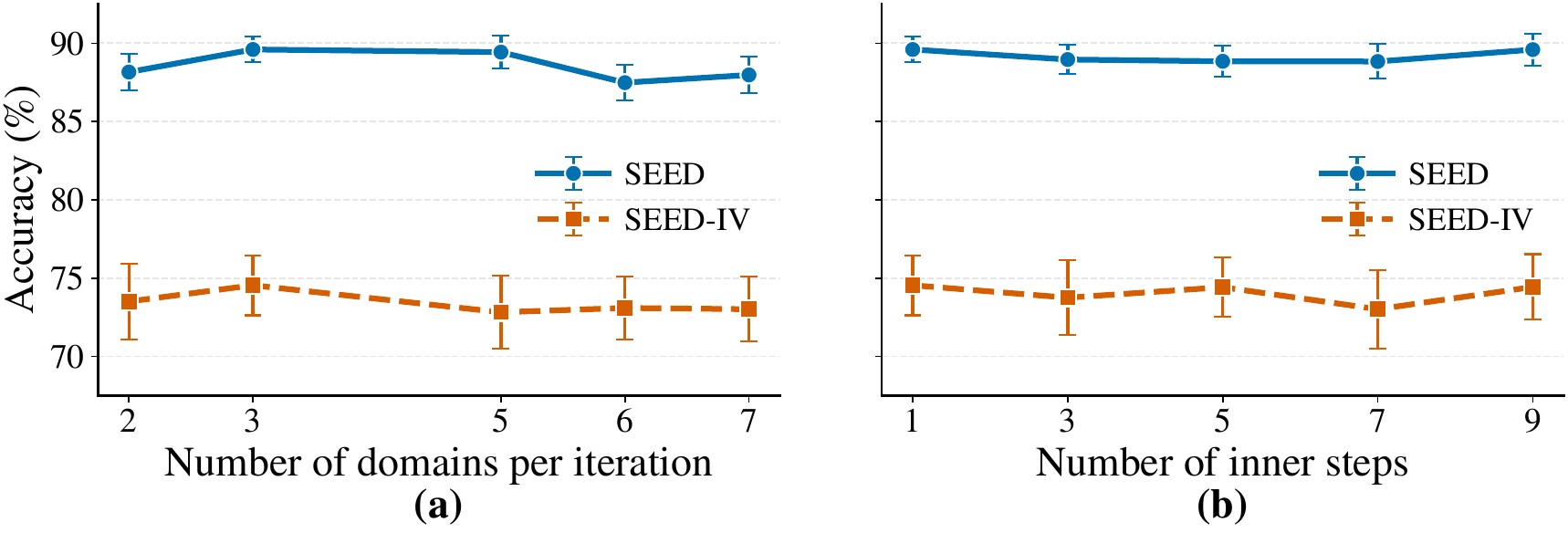}
    \caption{Sensitivity to episodic meta-training parameters on SEED and SEED-IV. (a) Accuracy with different numbers of source domains sampled per meta-iteration. (b) Accuracy with different numbers of inner-loop adaptation steps. Error bars denote the standard deviation across LOSO target subjects.}
    \label{fig:domains-inner-steps}
\end{figure}

We analyze the sensitivity of TACL-DG to the number of source domains sampled per meta-iteration, denoted by $M$, and the number of inner-loop adaptation steps, denoted by $R$. We vary one parameter at a time while keeping all other settings fixed. Figure~\ref{fig:domains-inner-steps} reports the mean accuracy and standard deviation across LOSO target subjects on SEED and SEED-IV.

\noindent\textbf{Number of domains per iteration.}
As shown in Figure~\ref{fig:domains-inner-steps}(a), the performance on both datasets remains relatively stable across the tested values of $M$. The mean accuracy varies within approximately $2.1\%$ on SEED and $1.7\%$ on SEED-IV, with overlapping standard-deviation ranges across the settings. The default $M=3$ achieves the highest mean accuracy on both datasets.

\noindent\textbf{Number of inner-loop steps.}
Figure~\ref{fig:domains-inner-steps}(b) shows similarly stable performance for $R\in\{1,3,5,7,9\}$. SEED remains close to $89\%$, while the variations on SEED-IV are small relative to the across-subject standard deviations. We therefore retain the default $R=1$. Overall, TACL-DG is robust to both meta-training parameters over the evaluated ranges.

\subsection{Stability of Channel Selection}
\label{app:selection-stability}

TACL-DG jointly learns a channel subset and a predictor under a fixed channel budget. We examine how the learned subsets vary across LOSO folds, datasets, and random seeds to characterize the consistency of electrode selection under different training conditions. Specifically, we assess sensitivity to source-subject composition across LOSO folds, compare selection patterns across datasets, and evaluate reproducibility across repeated runs with different random seeds.
% Motivated by these observations, we introduce BudgetTACL-DG as a variant for investigating more stable channel selection through a budget-constrained continuous surrogate.

\noindent\textbf{Consistency across LOSO folds.}
% \label{app:stability-folds}
We quantify electrode selection frequency as the proportion of LOSO folds in which each electrode belongs to the learned 12-channel subset, using 15 folds for SEED and SEED-IV and 32 folds for DEAP-V and DEAP-A. Table~\ref{tab:cross-fold-selection} lists the 12 most frequently selected electrodes for each task.

\begin{table}[H]
    \centering
    \small
    \setlength{\tabcolsep}{3pt}
    \begin{tabular}{@{}lp{0.78\columnwidth}@{}}
        \toprule
        \textbf{Task} & \textbf{Channels (selection frequency, \%)} \\
        \midrule
        SEED & {\raggedright T7~(93.3), P2~(73.3), F8~(60.0), C1~(60.0), FPZ~(53.3), CP2~(53.3), P3~(53.3), P1~(53.3), F2~(46.7), T8~(46.7), CB2~(46.7), FP1~(33.3)\par} \\
        \midrule
        SEED-IV & {\raggedright P2~(73.3), CP6~(66.7), FC1~(60.0), FPZ~(53.3), T7~(53.3), CZ~(53.3), FT7~(46.7), CP3~(46.7), P5~(46.7), PZ~(46.7), FP2~(40.0), CPZ~(40.0)\par} \\
        \midrule
        DEAP-V & {\raggedright FC2~(81.2), CP6~(75.0), P4~(71.9), PO4~(71.9), Fz~(59.4), FP1~(56.2), F7~(56.2), AF4~(56.2), O2~(56.2), Oz~(53.1), C3~(50.0), CP5~(46.9)\par} \\
        \midrule
        DEAP-A & {\raggedright O2~(65.6), FP1~(62.5), C4~(62.5), FC1~(56.2), O1~(56.2), AF4~(56.2), FC2~(56.2), F7~(53.1), PO3~(53.1), Fz~(53.1), F8~(43.8), Cz~(43.8)\par} \\
        \bottomrule
    \end{tabular}
    \caption{Electrode selection frequencies across LOSO folds. For each task, the 12 most frequently selected electrodes are listed in descending order. Values in parentheses denote the percentage of folds in which each electrode is selected. The entries summarize individual electrode frequencies across folds.}
    \label{tab:cross-fold-selection}
\end{table}

The selection frequencies reveal recurring preferences for certain electrodes across LOSO folds, with T7 selected in 14 of 15 folds (93.3\%) on SEED. Nevertheless, no electrode is selected in every fold of any task, and the overall channel configuration varies across folds. This variability may reflect inter-subject differences and stochastic optimization: each LOSO fold changes the source-subject composition and the source-to-source transfer tasks, potentially altering the estimated predictive utility of individual electrodes. When electrodes near the Top-$K$ threshold receive similar scores, small ranking changes can alter subset membership.

\begin{figure*}[t]
    \centering
    \includegraphics[width=0.8\textwidth]{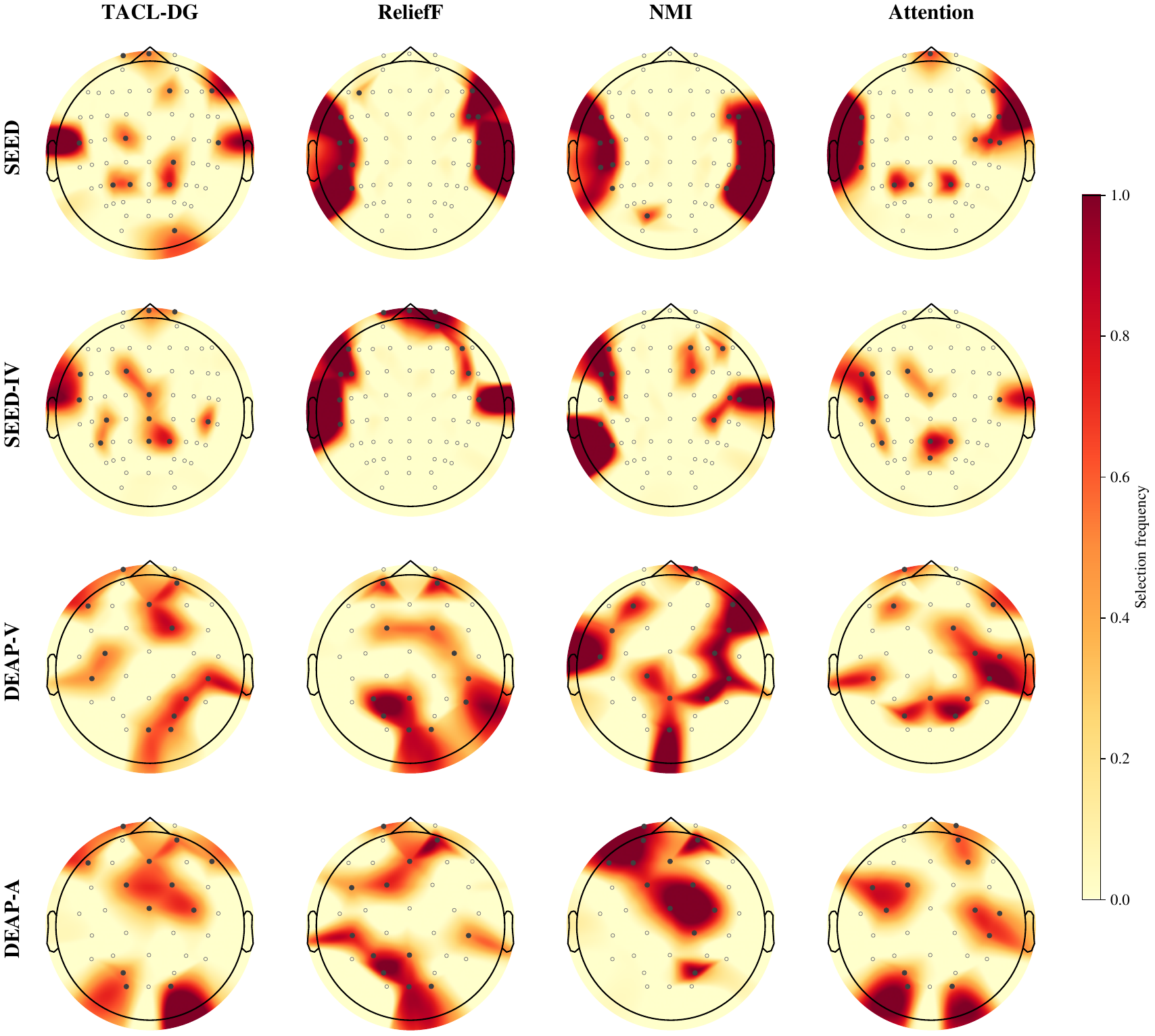}
    \caption{Electrode selection frequencies across datasets and recognition tasks. Rows correspond to SEED, SEED-IV, DEAP-V, and DEAP-A, and columns correspond to TACL-DG, ReliefF, NMI, and attention-based selection. Color denotes the proportion of LOSO folds in which each electrode is included in the selected 12-channel subset.}
    \label{fig:cross-dataset-selection}
\end{figure*}

\noindent\textbf{Selection patterns across datasets.}
% \label{app:stability-datasets}
Figure~\ref{fig:cross-dataset-selection} compares electrode selection frequencies across four recognition tasks for TACL-DG, ReliefF, NMI, and attention-based selection. TACL-DG exhibits spatially distributed selection patterns across tasks, while the locations of frequently selected electrodes vary. On SEED and SEED-IV, recurring selections span temporal, frontal, central, and parietal sites. On DEAP-V, prominent selections include right frontocentral and posterior sites, whereas DEAP-A shows more pronounced bilateral occipital selections alongside frontal and central coverage. The differences between DEAP-V and DEAP-A, which share the same electrode configuration, further indicate task-dependent selection preferences. ReliefF, NMI, and attention-based selection also exhibit changes across datasets and tasks. These observations suggest that channel selection reflects dataset- and task-specific predictive information.

\noindent\textbf{Consistency across random seeds.}
% \label{app:stability-seeds}
We examine the reproducibility of aggregate channel preferences across five random seeds (20--24). For each seed, we aggregate electrode selection counts over all LOSO folds using the channel subsets and retain the 12 most frequently selected electrodes, breaking ties by the original dataset channel order. Table~\ref{tab:seed-selection} groups electrodes by this frequency.

\begin{table*}[t]
    \centering
    \small
    \setlength{\tabcolsep}{6pt}
    \begin{tabular}{@{}llp{0.70\textwidth}@{}}
        \toprule
        \textbf{Task} & \textbf{Frequency (seeds)} & \textbf{Electrodes} \\
        \midrule
        SEED & 100\% (5/5) & F8, T7, T8, P1, P2 \\
         & 80\% (4/5) & FPZ, C1, P3 \\
         & 60\% (3/5) & CPZ, CP2 \\
         & 40\% (2/5) & FP2, AF4, F2, FT7, O2 \\
         & 20\% (1/5) & FP1, F4, C4, CP3, CP4, OZ, CB2 \\
        \midrule
        SEED-IV & 100\% (5/5) & T7, P2 \\
         & 80\% (4/5) & FPZ, CZ, CP4 \\
         & 60\% (3/5) & FP1, FT7, FC1, TP7, CP3, PZ \\
         & 40\% (2/5) & FP2, FC6, CPZ, CP6 \\
         & 20\% (1/5) & F7, F2, C1, T8, CP5, P7, P5, P1, P8, PO6, OZ, CB2 \\
        \midrule
        DEAP-V & 100\% (5/5) & C3, FC2 \\
         & 80\% (4/5) & Oz, Fz, PO4 \\
         & 60\% (3/5) & FP1, CP5, Cz, CP6, O2 \\
         & 40\% (2/5) & AF3, F7, PO3, AF4, F4, C4, T8 \\
         & 20\% (1/5) & FC5, FC1, P3, O1, Pz, FP2, F8, P4, P8 \\
        \midrule
        DEAP-A & 100\% (5/5) & FP1, AF4 \\
         & 80\% (4/5) & PO3, O1, C4 \\
         & 60\% (3/5) & P3, Fz, F8, FC2, Cz, O2 \\
         & 40\% (2/5) & F7, FC5, FC1, T7, CP5, P8 \\
         & 20\% (1/5) & AF3, F3, CP1, Oz, Pz, F4, FC6, T8 \\
        \bottomrule
    \end{tabular}
    \caption{Electrode recurrence across five seed-specific Top-12 lists. Each list is obtained by aggregating Channel selections over all LOSO folds for one seed. Electrodes are grouped by the number of aggregated lists in which they occur.}
    \label{tab:seed-selection}
\end{table*}

A core set of electrodes appears in all five aggregated lists. On SEED, this set comprises F8, T7, T8, P1, and P2. SEED-IV, DEAP-V, and DEAP-A each retain two electrodes across all five lists: T7 and P2, C3 and FC2, and FP1 and AF4, respectively. Other electrodes occur less consistently, indicating variation in aggregate selection preferences across random seeds. The LOSO partitions remain the same across seeds, while training randomness can alter the learned subsets and their resulting frequency rankings.

\subsection{Limitations}
\label{app:limitations}
The selected channel configuration varies across subject splits, datasets, and random seeds, as shown in Appendix~E. Changes in source-subject composition and recognition tasks can alter the predictive utility of individual electrodes, while training randomness can affect their learned rankings. The current objective optimizes transfer performance under a channel budget without explicitly enforcing selection consistency across these conditions. Consequently, each trained model uses a fixed subset at deployment, but independently trained models may select different electrodes. This variability complicates the use of a common hardware layout across training populations and tasks.

TACL-DG jointly learns the channel subset and predictor for a prespecified budget $K$. This budget determines the number of active channels during sparse training and the input dimensions retained in the pruned deployment model. Channel scores and predictor parameters are therefore optimized for the chosen acquisition configuration. Changing $K$ requires rerunning joint channel selection and predictor training in the current workflow. Evaluating several budgets or adapting the model to devices with different channel capacities consequently requires separate training runs, increasing the computational cost of deployment preparation.

% \noindent\textbf{Implications and future directions.}
% \label{app:stability-implications}
% Taken together, these analyses reveal recurring electrode preferences alongside variation across source-subject splits, datasets, and random seeds. Future work could investigate selection-consistency regularization across training splits and repeated runs, together with anatomically informed group-sparsity constraints, to encourage reproducible regional coverage and electrode configurations. Evaluating shared channel subsets across datasets and recognition tasks would further clarify the trade-off between task-specific predictive utility and a common hardware layout, supporting the development of fixed electrode configurations for cross-subject deployment.